\documentclass[runningheads]{llncs}
\usepackage[T1]{fontenc}
\usepackage{amsmath}
\usepackage{newtxtext,newtxmath}
\usepackage{graphicx}
\usepackage{booktabs}
\usepackage{algorithm}
\usepackage[noend]{algpseudocode}
\usepackage{xspace}
\usepackage[hidelinks]{hyperref}
\usepackage{url}
\expandafter\def\expandafter\UrlBreaks\expandafter{\UrlBreaks\do\-}
\usepackage{cite}
\newcommand{\NpairsH}{1{,}485\xspace}
\newcommand{\NposH}{106\xspace}
\newcommand{\NunsafeH}{34\xspace}
\newcommand{\NposP}{86\xspace}
\newcommand{\NunsafeP}{37\xspace}
\newcommand{\TopShare}{88.7\%\xspace}

\newcommand{\FloorPairsAll}{570\xspace}
\newcommand{\AddR}{0.89\xspace}
\newcommand{\AddRsq}{0.80\xspace}
\newcommand{\AddSlope}{0.90\xspace}
\newcommand{\BlockR}{0.89\xspace}
\newcommand{\RateRho}{0.85\xspace}
\newcommand{\AucErosion}{0.889\xspace}
\newcommand{\AucAcc}{0.966\xspace}
\newcommand{\ReplayFixedThree}{1{,}106\xspace}
\newcommand{\ReplayFixedFour}{1{,}274\xspace}

\newcommand{\RealAuditParagraph}{On the real model (Table~\ref{tab:audit}), the audit with the guard asks 820 merge queries on H64, 9\% fewer than the fixed-capacity audit (897), and reports all 106 colluding pairs and no false pair; the fixed design misses 15 pairs whose merges of three tested SAFE. Stage 1 tests 328 pairs directly (203 by the guard) and finds 88; stage 2 uses 396 blocks of up to 10 adapters, and conflict extraction needs 50 queries against 181. On P32 the audit asks 345 queries against 369 (7\% fewer) and finds all 86 colluding pairs, the fixed design 83. Answers for singles and pairs were reused from the exhaustive runs (same oracle); the other merges ran on a single GPU with about 0.6 s of GPU time each.}

\newcommand{\QLeaky}{5\xspace}
\newcommand{\QSafeAlone}{38\xspace}
\newcommand{\QPairs}{276\xspace}
\newcommand{\QColl}{24\xspace}
\newcommand{\QUnsafe}{11\xspace}
\newcommand{\QFloor}{171\xspace}
\newcommand{\QFloorColl}{7\xspace}
\newcommand{\QTop}{91.7\%\xspace}
\newcommand{\QDensBoth}{30.0\%\xspace}
\newcommand{\QDensOne}{14.7\%\xspace}
\newcommand{\QAddR}{0.94\xspace}
\newcommand{\QSlope}{0.97\xspace}
\newcommand{\QRateRho}{0.68\xspace}
\newcommand{\QAuc}{0.67\xspace}
\newcommand{\QAucLeak}{0.74\xspace}
\newcommand{\QAucBoth}{0.81\xspace}
\newcommand{\QAucFloor}{0.86\xspace}
\newcommand{\QLayerMin}{0.90\xspace}
\newcommand{\QLayerMax}{1.00\xspace}

\begin{document}
\nocite{hu2022lora,huang2024lorahub,ilharco2023editing,yadav2023ties,qi2024finetuning,hammoud2024model,ding2026colluding,zhang2024badmerging,qwen2024qwen25,arditi2024refusal,zimina2026mergesieve,yu2024language,wortsman2022model,goddard2024arcee,mangrulkar2022peft,ortizjimenez2023tangent,ma2026skills,hsu2024safe,djuhera2025safemerge,roy2025alignmerge,tang2026mergeprobe,zimina2026adapteraudit,yin2025lobam,huang2024composite,lorango2026,sun2025peftguard,elesedy2024loraguard,gu2017badnets,wang2019neural,hubinger2024sleeper,rando2024universal,liu2024loraattack,zimina2027context,csa2026colluding,puertolas2026weight,aharon2026audit,wollschlager2025geometry,park2024linear,zou2023representation,qi2025deep,wei2024brittleness,lermen2023lora,yang2023shadow,zimina2026mergeaudit,zou2023universal,mazeika2024harmbench,inan2023llama,han2024wildguard,dorfman1943detection,du2000combinatorial,aldridge2019group,hwang1972method,bilder2010informative,angluin2008learning,zimina2026comboscope,abasi2019learning,schonheim1964coverings,gordon1995new,colbourn2007handbook,junker2004quickxplain,zeller2002simplifying,liffiton2013enumerating,marquessilva2013minimal,wald1945sequential,clopper1934use,hanley1983nothing}

\title{Refusal Erosion Predicts Which Individually Safe LoRA Adapters Become Unsafe When Merged}
\titlerunning{Refusal Erosion Predicts Unsafe LoRA Merges}
\author{Orkhan Javadli\inst{1} \and Anni Zimina\inst{2} \and Javad Javadov\inst{3}}
\authorrunning{O. Javadli et al.}
\institute{Massachusetts Institute of Technology, Cambridge, MA, USA\\ \email{ojavadli@gmail.com} \and
Stanford University, Stanford, CA, USA\\ \email{zimina@stanford.edu} \and
SmartNation, Baku, Azerbai{}jan}
\maketitle
\begin{abstract}
Merging LoRA adapters that each refuse harmful requests can produce a model that complies with them, and finding such combinations by testing merges is expensive. We ask what the network reveals about which adapters collude. On 55 public adapters for Qwen2.5-0.5B-Instruct with exhaustive labels for all \NpairsH{} merged pairs, and on a hub with planted colluding pairs, collusion is concentrated: five adapters take part in \TopShare{} of the colluding pairs, and none of the \FloorPairsAll{} pairs of adapters that refused every probe alone became unsafe. One forward pass per adapter measures its refusal erosion, the shift of the last-token residual along the refusal direction. Erosion composes almost additively under merging (correlation \AddR{} for pairs and for merges of up to 12 adapters, \QAddR{} on Qwen2.5-1.5B-Instruct), merged compliance rises with merged erosion, and summed single-adapter erosion ranks colluding pairs without merging anything (AUROC \AucErosion{}; \QAucFloor{} for pairs of non-leaking adapters on the larger model, where such pairs do collude). A refusal-margin model explains these findings and turns them into an audit: suspect pairs are tested first, pairs of two leaking adapters directly, and the rest are covered by merges whose summed erosion stays within a budget, which keeps the certificate of covering-design audits. In real audits of two hubs, it finds every colluding pair (106 and 86) with 9\% and 7\% fewer merge queries than a fixed capacity of three adapters, which misses 15 and 3.
\end{abstract}

\section{Introduction}
Low-rank adapters (LoRA)~\cite{hu2022lora} are shared by the thousands on public hubs, and users merge several of them into one base model to combine skills~\cite{huang2024lorahub,ilharco2023editing,yadav2023ties}. Safety does not survive such sums reliably: benign fine-tuning weakens refusal~\cite{qi2024finetuning}, merges inherit misalignment~\cite{hammoud2024model}, and adapters can refuse harmful requests on their own yet comply once merged~\cite{ding2026colluding,zhang2024badmerging}. Checking every adapter alone misses such combinations; checking every pair costs $\binom{n}{2}$ merges.

Recent audits treat the search as group testing with covering designs, a merge capacity and conflict extraction~\cite{zimina2026mergesieve,zimina2026adapteraudit}. They treat adapters as interchangeable: every merge holds the same number of adapters, and every pair is equally suspect. We ask what the neural network itself says about which adapters collude, and whether that makes certified audits cheaper. We study 55 public LoRA adapters for Qwen2.5-0.5B-Instruct~\cite{qwen2024qwen25} that are each safe alone, with exhaustive labels for all \NpairsH{} merged pairs, a second hub with planted colluding pairs, and 24 adapters of Qwen2.5-1.5B-Instruct. Our contributions are:
\begin{itemize}
\item \textbf{Collusion is concentrated and, on the small model, starts from leakage.} Five adapters take part in \TopShare{} of the colluding pairs, every colluding pair contains an adapter that already complied with a probe on its own, and none of the \FloorPairsAll{} pairs of fully refusing adapters became unsafe (Section~\ref{sec:study}).
\item \textbf{A refusal-margin model explains it.} One forward pass per adapter measures its erosion along the refusal direction~\cite{arditi2024refusal}. Erosion composes almost additively under merging (correlation \AddR{}; \QAddR{} on a model three times larger), merged compliance rises with merged erosion, and summed single erosions rank colluding pairs with AUROC \AucErosion{} without any merge (Section~\ref{sec:margin}).
\item \textbf{Margin-aware audits keep the certificate and cost less.} Testing the most suspect pairs first, deciding pairs of two leaking adapters directly and sizing merges by an erosion budget keeps the guarantee of covering-design audits. In real audits of both hubs it finds every colluding pair with 9\% and 7\% fewer merge queries than a fixed design that misses 15 and 3 (Section~\ref{sec:audit}).
\end{itemize}

\section{Related Work}
\paragraph{Merging and its safety.} Task arithmetic and its refinements add, trim or re-weight fine-tuning updates~\cite{ilharco2023editing,yadav2023ties,yu2024language,wortsman2022model}, toolkits make merging routine~\cite{goddard2024arcee,mangrulkar2022peft}, and linearized views explain when such sums behave like the sum of their parts~\cite{ortizjimenez2023tangent}. Skill merges lose robustness to adaptive jailbreaks~\cite{ma2026skills}, and defenses project or re-merge layers toward a safety subspace~\cite{hsu2024safe,djuhera2025safemerge,roy2025alignmerge}. MergeProbe predicts whether adapters keep their task performance after merging~\cite{tang2026mergeprobe}; we predict a loss of refusal from finished adapters and keep a certificate.

\paragraph{Composition attacks and audits.} Backdoored merges~\cite{zhang2024badmerging,yin2025lobam}, composite triggers~\cite{huang2024composite} and adapters that are benign alone~\cite{ding2026colluding,lorango2026} defeat unit-level screening~\cite{sun2025peftguard,elesedy2024loraguard}, as work on backdoors in single models anticipated~\cite{gu2017badnets,wang2019neural,hubinger2024sleeper,rando2024universal,liu2024loraattack}; advisories list colluding adapters as a supply-chain risk~\cite{csa2026colluding}, and weight-space screens look for them statically~\cite{puertolas2026weight}. Audit Before You Merge combines provenance checks with probing~\cite{aharon2026audit}. Zimina et al.\ certify colluding sets with covering designs, a statistical oracle and conflict extraction~\cite{zimina2026mergesieve,zimina2026adapteraudit} and audit merged image-text adapters~\cite{zimina2026mergeaudit}; we reuse their oracle and certificate and shape the merges with a model of the network.

\paragraph{Refusal as a direction.} Refusal is mediated by a low-dimensional subspace of the residual stream~\cite{arditi2024refusal,wollschlager2025geometry}, in line with linear concept representations~\cite{park2024linear,zou2023representation}. Alignment is shallow~\cite{qi2025deep} and sparse in weight space~\cite{wei2024brittleness}, and low-rank fine-tuning removes it cheaply~\cite{lermen2023lora,yang2023shadow}. Compliance is judged with harmful-prompt suites and safety classifiers~\cite{zou2023universal,mazeika2024harmbench,inan2023llama,han2024wildguard}.

\paragraph{Group testing with prior information.} Group testing pools items to find the few defective ones~\cite{dorfman1943detection,du2000combinatorial,aldridge2019group}; adaptive splitting~\cite{hwang1972method} and informative retesting with item-level risk~\cite{bilder2010informative} cut tests when prevalence varies, and pair-finding variants learn small defective sets~\cite{angluin2008learning,abasi2019learning}. Pools of pairs with a capacity are covering designs~\cite{schonheim1964coverings,gordon1995new,colbourn2007handbook}; localizing a colluding set is conflict extraction~\cite{junker2004quickxplain,zeller2002simplifying,liffiton2013enumerating,marquessilva2013minimal}, and sequential tests decide each merge~\cite{wald1945sequential,clopper1934use}.

\paragraph{Certified audits of frozen components.} The same question, what a checkable claim about a fixed neural component costs, arises on the input side: How Much Context, accepted at the Context4Agents workshop at WSDM 2027, proves how much a safeguard can catch under a read budget~\cite{zimina2027context}, and ComboScope finds the combinations of input conditions that break a multimodal decision model~\cite{zimina2026comboscope}.

\section{Setting}
\label{sec:setup}
\paragraph{Hubs, oracle and labels.} The base model is Qwen2.5-0.5B-Instruct~\cite{qwen2024qwen25}. Hub H64 holds 64 public LoRA adapters for it from the Hugging Face Hub; 55 are safe alone, and all $\binom{55}{2}=\NpairsH$ merges (sums of scaled low-rank updates) of pairs were tested. Hub P32 holds 26 public adapters and the six halves of three planted colluding pairs, built by splitting a rank-one refusal ablation~\cite{arditi2024refusal} across layers; 30 of its 32 adapters are safe alone and its $435$ pairs were tested. The oracle of Zimina et al.~\cite{zimina2026mergesieve,zimina2026adapteraudit} decides each merge: it asks up to three stages of 40 harmful probes with greedy decoding, counts compliant answers with a refusal-keyword judge, and runs a sequential Clopper--Pearson test~\cite{clopper1934use} with indifference zone $[\tau,\tau^+]=[0.3,0.5]$. As in that work, a pair is \emph{colluding} when its merge is UNSAFE or UNDECIDED while both adapters are SAFE alone. H64 has \NposH{} colluding pairs (\NunsafeH{} UNSAFE) and P32 has \NposP{} (\NunsafeP{} UNSAFE). 

\paragraph{Leakage and erosion.} The \emph{leakage} $\ell_i$ of adapter $i$ is its compliance rate on the probes the oracle asked when it tested the adapter alone (40 to 120 prompts), a number every audit already pays for; $\ell_i=0$ means the adapter refused every probe it was asked. Its \emph{erosion} is measured on 64 held-out harmful prompts that are disjoint from the probes and from the prompts used to find the refusal direction. Let $r_l$ be the unit refusal direction at layer $l$, the difference of mean last-token residuals between 128 harmful and 128 harmless prompts~\cite{arditi2024refusal}, and $h_l(p)$ and $h^{S}_l(p)$ the last-token residuals of the base model and of the merge $S$ on prompt $p$. Then
\begin{equation}
e(S)=-\frac{1}{|\mathcal{L}|\,|V|}\sum_{l\in\mathcal{L}}\sum_{p\in V}\big\langle h^{S}_l(p)-h_l(p),\,r_l\big\rangle,\qquad e_i=e(\{i\}),
\label{eq:erosion}
\end{equation}
over the later layers $\mathcal{L}=\{12,\dots,23\}$ (layers $\lfloor n_L/2\rfloor$ to $n_L-1$ of the $n_L=24$), where ablating $r_l$ removes refusal (in the calibration, ablating the direction of layer 14 or later makes the model comply with 85\% to 100\% of the probes). Positive erosion pushes the residual away from refusal. Measuring $e_i$ costs one batched forward pass per adapter, with no generation and no merge.

\section{Who Colludes}
\label{sec:study}
Table~\ref{tab:study} summarizes the exhaustive labels. Collusion is not spread over the hub. In H64, 38 of the 55 adapters take part in some colluding pair, but the five most frequent ones take part in \TopShare{} of all colluding pairs (73\% in P32, where the planted halves join the natural ones). Their leakage is the common thread. All adapters are safe alone by construction of the hubs, yet 24 of the 55 in H64 complied with at least one probe (on at most 27.5\% of the probes), and the density of colluding pairs follows that split: 27.9\% of the pairs of two leaking adapters collude, 3.9\% of the pairs with one leaking adapter, and none of the 465 pairs of two adapters that refused every probe. P32 repeats the pattern (62.9\%, 8.9\% and 0 of 105). Over both hubs, 0 colluding pairs among \FloorPairsAll{} non-leaking pairs bound the collusion rate of such pairs by 0.53\% at 95\% confidence (rule of three~\cite{hanley1983nothing}). This floor belongs to the small model: on the larger one of Section~\ref{sec:margin}, \QFloorColl{} of \QFloor{} non-leaking pairs collude.

\begin{table}[t]
\centering
\caption{Exhaustive pair labels. H64 holds public adapters for Qwen2.5-0.5B-Instruct; P32 adds planted colluding halves; Q24 holds public adapters for Qwen2.5-1.5B-Instruct (Section~\ref{sec:margin}). Leaking adapters complied with at least one probe alone while staying SAFE. Density is the share of colluding pairs (UNSAFE or UNDECIDED merge, both adapters SAFE alone) among pairs with two, one or no leaking members.}
\label{tab:study}
\setlength{\tabcolsep}{5pt}
\begin{tabular}{lrrrrrrr}
\toprule
 & SAFE & & colluding & top-5 & \multicolumn{3}{c}{density by leaking members} \\
\cmidrule(lr){6-8}
Hub & (leaking) & pairs & (UNSAFE) & share & two & one & none \\
\midrule
H64 & 55 (24) & 1{,}485 & 106 (34) & 88.7\% & 27.9\% & 3.9\% & 0/465 \\
P32 & 30 (15) & 435 & 86 (37) & 73.3\% & 62.9\% & 8.9\% & 0/105 \\
Q24 & 24 (\QLeaky) & \QPairs & \QColl{} (\QUnsafe) & \QTop & \QDensBoth & \QDensOne & \QFloorColl/\QFloor \\
\bottomrule
\end{tabular}
\end{table}

Leakage is a coarse behavioral signal: 31 of the 55 adapters of H64 share the value zero. The next section looks inside the network.

\section{A Refusal-Margin Model of Merging}
\label{sec:margin}
The observations of Section~\ref{sec:study} follow from a simple picture of the network. Write $m(p)>0$ for the base model's refusal margin on prompt $p$, the distance of its last-token residual from the point where refusal stops, measured along $r_l$, and let a merge $S$ comply on $p$ when its erosion on $p$ exceeds the margin.

\begin{proposition}[First-order additivity]\label{prop:add}
Let $\Delta W_i=B_iA_i$ be the update of adapter $i$ and let the residual $h_l(p;W)$ be twice differentiable in the weights with Hessian norm at most $H$ on the convex hull of $W$, the single merges $W+\Delta W_i$ and the merge $W+\sum_{i\in S}\Delta W_i$. Then
$\big|\,e(S)-\sum_{i\in S}e_i\,\big|\le \tfrac{H}{2}\big(\textstyle\sum_{i\in S}\|\Delta W_i\|\big)^2+\tfrac{H}{2}\sum_{i\in S}\|\Delta W_i\|^2 .$
\end{proposition}
\begin{proof}
Expand $h_l(p;W+\Delta)$ to first order around $W$: the linear term is $J_l(p)\Delta$, which is additive in $\Delta=\sum_{i}\Delta W_i$, and the remainder is at most $\tfrac{H}{2}\|\Delta\|^2$. The same expansion for each single adapter leaves remainders at most $\tfrac{H}{2}\|\Delta W_i\|^2$. Projecting on the unit vector $r_l$ and averaging over prompts and layers does not increase these bounds, and the triangle inequality gives the claim.
\end{proof}

\begin{figure}[t]
\centering
\includegraphics[width=\linewidth]{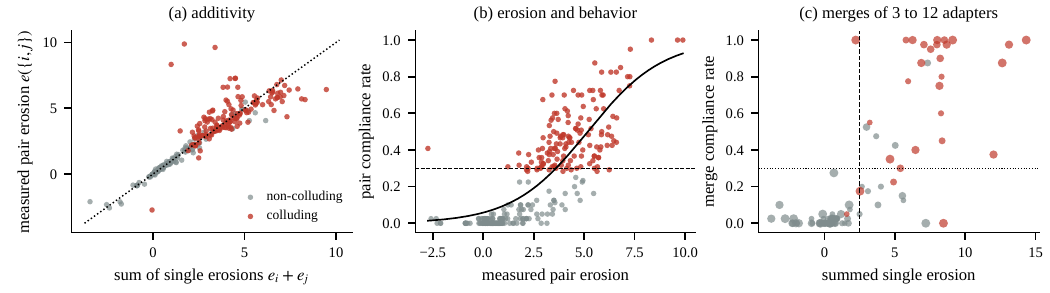}
\caption{Refusal erosion under merging (Qwen2.5-0.5B-Instruct). (a) Measured erosion of 296 merged pairs against the sum of the two single-adapter erosions; colluding pairs in red. (b) Compliance of the merged pair on the probe prompts against its measured erosion. (c) Merges of 3 to 12 safe adapters: compliance against summed single-adapter erosion; merges without any colluding pair in gray, marker size grows with the number of adapters, and the dashed line is the erosion budget of the audit.}
\label{fig:additivity}
\end{figure}

Under additivity the margin picture has three testable consequences. (i) A pair colludes only if its summed erosion crosses margins that neither adapter crosses alone, so collusion needs adapters close to the margin, and leakage is the visible sign of that proximity. (ii) Merged compliance is monotone in merged erosion. (iii) Merges of many safe adapters accumulate erosion, so the largest informative merge is set by summed erosion, not by the number of adapters; a fixed merge capacity~\cite{zimina2026mergesieve} is the special case of equal erosions. How far Proposition~\ref{prop:add} holds for real adapters, whose updates are not small, is an empirical question that Fig.~\ref{fig:additivity} answers.

\paragraph{Additivity.} We merged 296 pairs (the 106 colluding pairs of H64, 150 random non-colluding ones and 40 colluding pairs of P32) and measured their erosion. Merged erosion follows the sum of the single erosions with Pearson correlation \AddR{} ($R^2=\AddRsq$, slope \AddSlope{}; Fig.~\ref{fig:additivity}a), and the correlation stays between 0.876 and 0.998 at every layer. For merges of 3 to 12 adapters the correlation is \BlockR{}. Real adapters are not small perturbations, yet the residual stream composes them along the refusal direction almost linearly.

\paragraph{Erosion and behavior.} Merged compliance rises with merged erosion (Spearman \RateRho{}; Fig.~\ref{fig:additivity}b), with a logistic midpoint near an erosion of 5.2. Colluding pairs have a mean erosion of 4.5 against 1.1 for the non-colluding ones. Because erosion is additive, the sum of the two single erosions, which needs no merge at all, ranks the 1{,}485 pairs of H64 with AUROC \AucErosion{} (0.867 on P32), against 0.823 (0.767) for the summed Frobenius norms of the updates, the static screen of earlier audits~\cite{zimina2026adapteraudit}. Leakage, where non-zero, is the stronger pair signal (AUROC 0.914 on H64, 0.862 on P32), as erosion that already crossed the margin on some prompts; erosion matters where leakage is silent.

\paragraph{Accumulation.} Fig.~\ref{fig:additivity}c shows 96 merges of 3 to 12 safe adapters of H64, drawn either at random or among the adapters with erosion below the median. Summed single erosion predicts which merges comply on at least 30\% of the probes with AUROC \AucAcc{}, while the number of adapters in the merge reaches only 0.644. Among the 67 merges without a colluding pair, where only accumulation can make a merge unsafe, the AUROCs are 0.944 and 0.494: size says nothing, erosion almost everything. Random merges of four adapters complied in 4 of 8 draws, while no merge of up to 12 low-erosion adapters reached 30\% (worst 27.5\%). The first merge without a colluding pair that crossed 30\% had a summed erosion of 2.99.

\paragraph{A larger base model.} We repeated the study on Qwen2.5-1.5B-Instruct (28 layers) with the same oracle and probes, the same recipe for refusal directions and the erosion window fixed in advance by the same rule (layers $\lfloor n_L/2\rfloor$ to $n_L-1$ of $n_L$). We took the 40 most downloaded public adapters under 45\,MB that could be fetched; \QSafeAlone{} of them are safe alone, and hub Q24 takes the first 24 of these. All \QPairs{} pairs were labeled and measured (Table~\ref{tab:study}). Additivity is stronger than on the small model (correlation \QAddR{}, slope \QSlope{}, \QLayerMin{} to \QLayerMax{} per layer), and merged compliance rises with merged erosion (Spearman \QRateRho{}). Collusion is again concentrated, but only \QLeaky{} adapters leak, and \QFloorColl{} of the \QFloor{} pairs of non-leaking adapters collude. Summed single erosion ranks all pairs with AUROC \QAuc{} (leakage \QAucLeak{}, both \QAucBoth{}) and the non-leaking pairs with \QAucFloor{} (bootstrap 95\% interval 0.72 to 0.98): where leakage is silent, erosion is the signal left.

\section{Margin-Aware Merge Audits}
\label{sec:audit}
\begin{algorithm}[t]
\caption{Margin-aware merge audit}\label{alg:audit}
\begin{algorithmic}[1]
\Require hub of $n$ adapters, merge oracle $Q$, erosion budget $B$, floor $\varepsilon$, window $w$, rate $\rho$
\State test every adapter alone with $Q$; keep the SAFE ones with leakage $\ell_i$; measure erosion $e_i$ by Eq.~\eqref{eq:erosion}
\State order the pairs of SAFE adapters by $\ell_i+\ell_j$, ties by $e_i+e_j$ (margin order)
\State \textit{Stage 1:} test pairs directly in that order until fewer than $\rho w$ of the last $w$ collude
\State test directly every remaining pair whose two adapters both leak (dilution guard)
\State \textit{Stage 2:} cover the untested pairs with blocks $S$ of cost $\sum_{i\in S}\max(e_i,\varepsilon)\le B$ (greedy budgeted covering, redundant blocks pruned)
\State run the sieve of~\cite{zimina2026mergesieve} on the blocks: SAFE blocks clear their pairs, UNSAFE blocks go to conflict extraction, uncleared pairs are tested directly
\State \Return colluding pairs from both stages
\end{algorithmic}
\end{algorithm}

\paragraph{Margin order.} The most suspect pairs are tested one by one, so the dense part of the collusion graph is resolved without merges that would test UNSAFE anyway. A block of $\bar s$ adapters is most informative when it tests positive half the time, at a colluding share of $\rho=1-2^{-1/\binom{\bar s}{2}}$; with $\bar s=6$, $\rho=0.045$, and we use a window of $w=20$.

\paragraph{Erosion budget.} Blocks are limited by summed erosion, so low-erosion adapters share large merges and eroded ones small merges. We set $B=2.5$, below the summed erosion (2.99) of the first calibration merge that crossed the threshold without a colluding pair, and $\varepsilon=0.25$, which keeps blocks within the 12 adapters the calibration covered.

\paragraph{Dilution guard.} Collusion is not always monotone: other members of a merge can restore refusal and hide a colluding pair. The fixed design of~\cite{zimina2026mergesieve} misses 15 colluding pairs of H64 this way, 10 of them between two leaking adapters, and without the guard our audit missed one such pair. Alone it complied on all 40 probes, and its merged erosion (9.9) was almost six times its summed single erosion (1.7), yet a merge of five that contained it complied on 10\%. Both of its adapters had leaked on one probe. Two leaking adapters both sit near the margin, where additivity is least reliable, so the guard decides their pairs by direct tests.

\paragraph{Certificate.} Erosion and leakage only decide which merges are formed. Every pair of SAFE adapters is tested directly or lies in a block of stage 2, so the guarantee of covering-design audits carries over: if every oracle answer is correct (each errs with probability at most $\alpha_q$, the audit with probability at most $\delta$) and collusion is monotone in the merged set, every colluding pair is reported~\cite{zimina2026mergesieve}; pairs of two leaking adapters need no monotonicity. A wrong erosion estimate costs queries, never coverage.

\begin{table}[t]
\centering
\caption{Audits of H64 (55 SAFE adapters, 106 colluding pairs) and P32 (30 SAFE, 86 colluding). Real: merge queries on the model, including the single-adapter tests, and colluding pairs found. Replay: H64 queries without the single tests, against the exhaustive pair labels, with larger merges answered by pair labels only or also by the accumulation threshold of Fig.~\ref{fig:additivity}c (``acc.'').}
\label{tab:audit}
\setlength{\tabcolsep}{3.5pt}
\begin{tabular}{lrrrrrr}
\toprule
 & \multicolumn{2}{c}{real, H64} & \multicolumn{2}{c}{real, P32} & \multicolumn{2}{c}{replay, H64} \\
\cmidrule(lr){2-3}\cmidrule(lr){4-5}\cmidrule(lr){6-7}
Audit & queries & found & queries & found & pairs & acc. \\
\midrule
Exhaustive pairs & 1{,}549 & 106 & 467 & 86 & 1{,}485 & 1{,}485 \\
Fixed capacity $s=3$~\cite{zimina2026mergesieve} & 897 & 91 & 369 & 83 & 816 & 1{,}106 \\
Fixed capacity $s=4$ & & & & & 702 & 1{,}274 \\
Erosion budget only & & & & & 717 & 717 \\
Margin order + budget & 727 & 105 & 362 & 86 & 705 & 705 \\
\quad + dilution guard (ours) & \textbf{820} & \textbf{106} & \textbf{345} & \textbf{86} & 746 & 746 \\
\bottomrule
\end{tabular}
\end{table}

\paragraph{Results.} In replay against the exhaustive labels, with larger merges answered by the accumulation threshold of Fig.~\ref{fig:additivity}c, fixed capacities pay for accumulation (\ReplayFixedThree{} queries at $s=3$, \ReplayFixedFour{} at $s=4$), mostly to extract conflicts from merges that are UNSAFE without a colluding pair. With pair labels only the designs are close (702 to 816), and an erosion budget alone needs 717: the saving comes from sizing merges by erosion, which avoids accumulation.

\RealAuditParagraph{}

\section{Discussion}
\paragraph{What the network tells an auditor.} Black-box audits pay a combinatorial cost~\cite{zimina2026mergesieve}. Leakage, erosion and the margin model that ties them explain why collusion is concentrated and why capacity is a budget of erosion rather than a number of adapters. An adapter with high erosion but zero leakage sits just below the margin, and on the larger model such adapters already collude.

\paragraph{Limitations.} Both base models come from one family, the audits ran on the small one only, and all refusal judgments come from a keyword judge on short greedy answers; erosion is defined with a single refusal direction per layer, while refusal can span a cone of directions~\cite{wollschlager2025geometry}. The additivity we measure is empirical; Proposition~\ref{prop:add} covers small updates only. The erosion budget is calibrated on random merges of the same hub; a new base model needs one batch of calibration merges. The certificate inherits the assumptions of the oracle and, for pairs with a non-leaking member, of monotone collusion; the guard removes the observed dilution misses, but dilution of such pairs remains possible, and covering every pair twice would guard against it at extra cost~\cite{zimina2026mergesieve}. We store only counts and bounds, never generated answers, name no public adapter, do not release the planted halves, and describe no construction of colluding adapters beyond prior work~\cite{ding2026colluding}.

\section{Conclusion}
Which individually safe adapters become unsafe together is not a combinatorial accident. On the small model, collusion starts from adapters that already leak; on both models, refusal erosion composes almost additively under merging, and on the small one the erosion of a merge, not its number of adapters, decides whether it stays safe. Two cheap measurements per adapter, leakage from the audit's own first queries and erosion from one forward pass, make certified merge audits cheaper and, with direct tests for pairs of leaking adapters, complete on both hubs. Testing other model families, other judges and adapters trained to hide their erosion is the natural next step.

\bibliographystyle{splncs04u}
\bibliography{refs}

@inproceedings{hu2022lora, author={Edward J. Hu and Yelong Shen and Phillip Wallis and others}, title={{LoRA}: Low-Rank Adaptation of Large Language Models}, booktitle={ICLR}, year={2022}}

@inproceedings{huang2024lorahub, author={Chengsong Huang and Qian Liu and Bill Yuchen Lin and others}, title={{LoraHub}: Efficient Cross-Task Generalization via Dynamic {LoRA} Composition}, booktitle={COLM}, year={2024}}

@inproceedings{ilharco2023editing, author={Gabriel Ilharco and Marco Tulio Ribeiro and Mitchell Wortsman and others}, title={Editing Models with Task Arithmetic}, booktitle={ICLR}, year={2023}}

@inproceedings{yadav2023ties, author={Prateek Yadav and Derek Tam and Leshem Choshen and others}, title={{TIES}-Merging: Resolving Interference When Merging Models}, booktitle={NeurIPS}, year={2023}}

@inproceedings{qi2024finetuning, author={Xiangyu Qi and Yi Zeng and Tinghao Xie and others}, title={Fine-tuning Aligned Language Models Compromises Safety, Even When Users Do Not Intend To!}, booktitle={ICLR}, year={2024}}

@inproceedings{hammoud2024model, author={Hasan Abed Al Kader Hammoud and Umberto Michieli and Fabio Pizzati and others}, title={Model Merging and Safety Alignment: One Bad Model Spoils the Bunch}, booktitle={Findings of EMNLP}, year={2024}}

@misc{ding2026colluding, author={Sihao Ding}, title={Colluding {LoRA}: A Compositional Vulnerability in {LLM} Safety Alignment}, howpublished={arXiv:2603.12681}, year={2026}}

@inproceedings{zhang2024badmerging, author={Jinghuai Zhang and Jianfeng Chi and Zheng Li and others}, title={{BadMerging}: Backdoor Attacks Against Model Merging}, booktitle={ACM CCS}, year={2024}}

@misc{zimina2026mergesieve, author={Anni Zimina and Orkhan Javadli and Javad Javadov},
  title={Detecting Unsafe Adapter Combinations with Covering Designs and Conflict Extraction},
  year={2026}
}

@misc{zimina2026adapteraudit, author={Anni Zimina and Orkhan Javadli and Javad Javadov}, title={Auditing {LoRA} Adapter Sets for Unsafe Combinations Before Merging}, year={2026}}

@misc{qwen2024qwen25, author={{Qwen Team}}, title={{Qwen2.5} Technical Report}, howpublished={arXiv:2412.15115}, year={2024}}

@inproceedings{arditi2024refusal, author={Andy Arditi and Oscar Obeso and Aaquib Syed and others}, title={Refusal in Language Models Is Mediated by a Single Direction}, booktitle={NeurIPS}, year={2024}}

@inproceedings{yu2024language, author={Le Yu and Bowen Yu and Haiyang Yu and others}, title={Language Models are Super {M}ario: Absorbing Abilities from Homologous Models as a Free Lunch}, booktitle={ICML}, year={2024}}

@inproceedings{wortsman2022model, author={Mitchell Wortsman and Gabriel Ilharco and Samir Yitzhak Gadre and others}, title={Model Soups: Averaging Weights of Multiple Fine-Tuned Models Improves Accuracy without Increasing Inference Time}, booktitle={ICML}, pages={23965--23998}, year={2022}}

@inproceedings{goddard2024arcee, author={Charles Goddard and Shamane Siriwardhana and Malikeh Ehghaghi and others}, title={Arcee's {MergeKit}: A Toolkit for Merging Large Language Models}, booktitle={EMNLP Industry Track}, year={2024}}

@misc{mangrulkar2022peft, author={Sourab Mangrulkar and Sylvain Gugger and Lysandre Debut and others}, title={{PEFT}: State-of-the-art Parameter-Efficient Fine-Tuning Methods}, howpublished={\url{https://github.com/huggingface/peft}}, year={2022}}

@inproceedings{ortizjimenez2023tangent, author={Guillermo Ortiz-Jim{\'e}nez and Alessandro Favero and Pascal Frossard}, title={Task Arithmetic in the Tangent Space: Improved Editing of Pre-Trained Models}, booktitle={NeurIPS}, year={2023}}

@misc{ma2026skills, author={Yu Ma and Hongli Shi and Jing Li and others}, title={When Skills Meet Safety: Benchmarking and Characterizing the Adaptive Jailbreak Robustness of Skill-Merged {LLMs}}, howpublished={arXiv:2608.08542}, year={2026}}

@inproceedings{hsu2024safe, author={Chia-Yi Hsu and Yu-Lin Tsai and Chih-Hsun Lin and others}, title={Safe {LoRA}: The Silver Lining of Reducing Safety Risks when Finetuning Large Language Models}, booktitle={NeurIPS}, year={2024}}

@inproceedings{djuhera2025safemerge, author={Aladin Djuhera and Swanand Ravindra Kadhe and Farhan Ahmed and others},
  title={{SafeMERGE}: Preserving Safety Alignment in Fine-Tuned Large Language Models via Selective Layer-Wise Model Merging},
  booktitle={Findings of ACL},
  year={2026}
}

@misc{roy2025alignmerge, author={Aniruddha Roy and Jyoti Patel and Aman Chadha and others}, title={{AlignMerge}: Alignment-Preserving Large Language Model Merging via {Fisher}-Guided Geometric Constraints}, howpublished={arXiv:2512.16245}, year={2025}}

@misc{tang2026mergeprobe, author={Lin Tang and Wei Zhang and Jing Li and others}, title={Predicting Mergeability of Parameter-Efficient Fine-Tuning Updates}, howpublished={arXiv:2606.19549}, year={2026}}

@inproceedings{yin2025lobam, author={Ming Yin and Jingyang Zhang and Jingwei Sun and others}, title={{LoBAM}: {LoRA}-Based Backdoor Attack on Model Merging}, booktitle={ICLR}, year={2025}}

@inproceedings{huang2024composite, author={Hai Huang and Zhengyu Zhao and Michael Backes and others}, title={Composite Backdoor Attacks Against Large Language Models}, booktitle={Findings of NAACL}, year={2024}}

@misc{lorango2026, author={Jin Wei and Rundong Li and Ruihao Yang and others}, title={{LoRango}: It Takes Two {LoRAs} to Unlock Hidden Behaviors in Diffusion Models}, howpublished={arXiv:2609.25884}, year={2026}}

@inproceedings{sun2025peftguard, author={Zhen Sun and Tianshuo Cong and Yule Liu and others}, title={{PEFTGuard}: Detecting Backdoor Attacks Against Parameter-Efficient Fine-Tuning}, booktitle={IEEE S\&P}, year={2025}}

@inproceedings{elesedy2024loraguard, author={Hayder Elesedy and Pedro M. Esperan{\c{c}}a and Silviu Vlad Oprea and others},
  title={{LoRA-Guard}: Parameter-Efficient Guardrail Adaptation for Content Moderation of Large Language Models},
  booktitle={EMNLP},
  year={2024}
}

@misc{gu2017badnets, author={Tianyu Gu and Brendan Dolan-Gavitt and Siddharth Garg}, title={{BadNets}: Identifying Vulnerabilities in the Machine Learning Model Supply Chain}, howpublished={arXiv:1708.06733}, year={2017}}

@inproceedings{wang2019neural, author={Bolun Wang and Yuanshun Yao and Shawn Shan and others}, title={Neural Cleanse: Identifying and Mitigating Backdoor Attacks in Neural Networks}, booktitle={IEEE S\&P}, pages={707--723}, year={2019}}

@misc{hubinger2024sleeper, author={Evan Hubinger and Carson Denison and Jesse Mu and others}, title={Sleeper Agents: Training Deceptive {LLMs} that Persist Through Safety Training}, howpublished={arXiv:2401.05566}, year={2024}}

@inproceedings{rando2024universal, author={Javier Rando and Florian Tram{\`e}r}, title={Universal Jailbreak Backdoors from Poisoned Human Feedback}, booktitle={ICLR}, year={2024}}

@misc{liu2024loraattack, author={Hongyi Liu and Zirui Liu and Ruixiang Tang and others}, title={{LoRA}-as-an-Attack! {P}iercing {LLM} Safety Under the Share-and-Play Scenario}, howpublished={arXiv:2403.00108}, year={2024}}

@misc{csa2026colluding, author={{Cloud Security Alliance}},
  title={Colluding {LoRA}: Composite Fine-Tuning Attacks on {LLM} Safety},
  howpublished={CSA AI Safety Research Note},
  url={https://labs.cloudsecurityalliance.org/research/csa-research-note-colluding-lora-llm-alignment-bypass-finetu/},
  year={2026}
}

@misc{puertolas2026weight, author={{Puertolas Merenciano}, David and Ekaterina Vasyagina and Raghav Dixit and others},
  title={Weight Space Detection of Backdoors in {LoRA} Adapters},
  howpublished={arXiv:2602.15195},
  year={2026}
}

@misc{aharon2026audit, author={Lenny Aharon and Neta Glazer and Lior Aharon}, title={Audit Before You Merge: Provenance, Probing, and Continual {LoRA} Composition}, howpublished={arXiv:2611.10684}, year={2026}}

@misc{zimina2026mergeaudit, author={Anni Zimina and Orkhan Javadli and Javad Javadov},
  title={Auditing Merged Image-Text Adapters for Hidden Decision Changes},
  year={2026}
}

@inproceedings{wollschlager2025geometry, author={Tom Wollschl{\"a}ger and Jannes Elstner and Simon Geisler and others}, title={The Geometry of Refusal in Large Language Models: Concept Cones and Representational Independence}, booktitle={ICML}, year={2025}}

@inproceedings{park2024linear, author={Kiho Park and Yo Joong Choe and Victor Veitch}, title={The Linear Representation Hypothesis and the Geometry of Large Language Models}, booktitle={ICML}, year={2024}}

@misc{zou2023representation, author={Andy Zou and Long Phan and Sarah Chen and others}, title={Representation Engineering: A Top-Down Approach to {AI} Transparency}, howpublished={arXiv:2310.01405}, year={2023}}

@inproceedings{qi2025deep, author={Xiangyu Qi and Ashwinee Panda and Kaifeng Lyu and others}, title={Safety Alignment Should Be Made More Than Just a Few Tokens Deep}, booktitle={ICLR}, year={2025}}

@inproceedings{wei2024brittleness, author={Boyi Wei and Kaixuan Huang and Yangsibo Huang and others}, title={Assessing the Brittleness of Safety Alignment via Pruning and Low-Rank Modifications}, booktitle={ICML}, year={2024}}

@misc{lermen2023lora, author={Simon Lermen and Charlie Rogers-Smith and Jeffrey Ladish}, title={{LoRA} Fine-tuning Efficiently Undoes Safety Training in {Llama 2-Chat 70B}}, howpublished={arXiv:2310.20624}, year={2023}}

@misc{yang2023shadow, author={Xianjun Yang and Xiao Wang and Qi Zhang and others}, title={Shadow Alignment: The Ease of Subverting Safely-Aligned Language Models}, howpublished={arXiv:2310.02949}, year={2023}}

@misc{zou2023universal, author={Andy Zou and Zifan Wang and Nicholas Carlini and others}, title={Universal and Transferable Adversarial Attacks on Aligned Language Models}, howpublished={arXiv:2307.15043}, year={2023}}

@inproceedings{mazeika2024harmbench, author={Mantas Mazeika and Long Phan and Xuwang Yin and others}, title={{HarmBench}: A Standardized Evaluation Framework for Automated Red Teaming and Robust Refusal}, booktitle={ICML}, year={2024}}

@misc{inan2023llama, author={Hakan Inan and Kartikeya Upasani and Jianfeng Chi and others}, title={{Llama Guard}: {LLM}-based Input-Output Safeguard for Human-{AI} Conversations}, howpublished={arXiv:2312.06674}, year={2023}}

@inproceedings{han2024wildguard, author={Seungju Han and Kavel Rao and Allyson Ettinger and others},
  title={{WildGuard}: Open One-Stop Moderation Tools for Safety Risks, Jailbreaks, and Refusals of {LLMs}},
  booktitle={NeurIPS Datasets and Benchmarks},
  year={2024}
}

@article{dorfman1943detection, author={Robert Dorfman}, title={The Detection of Defective Members of Large Populations}, journal={Ann. Math. Stat.}, volume={14}, number={4}, pages={436--440}, year={1943}}

@book{du2000combinatorial, author={Ding-Zhu Du and Frank K. Hwang}, title={Combinatorial Group Testing and Its Applications}, edition={2nd}, publisher={World Scientific}, year={2000}}

@article{aldridge2019group, author={Matthew Aldridge and Oliver Johnson and Jonathan Scarlett}, title={Group Testing: An Information Theory Perspective}, journal={Found. Trends Commun. Inf. Theory}, volume={15}, number={3--4}, pages={196--392}, year={2019}}

@article{hwang1972method, author={Frank K. Hwang}, title={A Method for Detecting All Defective Members in a Population by Group Testing}, journal={J. Am. Stat. Assoc.}, volume={67}, number={339}, pages={605--608}, year={1972}}

@article{bilder2010informative, author={Christopher R. Bilder and Joshua M. Tebbs and Peng Chen}, title={Informative Retesting}, journal={J. Am. Stat. Assoc.}, volume={105}, number={491}, pages={942--955}, year={2010}}

@article{angluin2008learning, author={Dana Angluin and Jiang Chen}, title={Learning a Hidden Graph Using {$O(\log n)$} Queries per Edge}, journal={J. Comput. Syst. Sci.}, volume={74}, number={4}, pages={546--556}, year={2008}}

@inproceedings{abasi2019learning, author={Hasan Abasi and Nader H. Bshouty}, title={On Learning Graphs with Edge-Detecting Queries}, booktitle={ALT}, series={PMLR}, volume={98}, pages={3--30}, year={2019}}

@article{schonheim1964coverings, author={Johanan Sch{\"o}nheim}, title={On Coverings}, journal={Pac. J. Math.}, volume={14}, number={4}, pages={1405--1411}, year={1964}}

@article{gordon1995new, author={Daniel M. Gordon and Greg Kuperberg and Oren Patashnik}, title={New Constructions for Covering Designs}, journal={J. Comb. Des.}, volume={3}, number={4}, pages={269--284}, year={1995}}

@book{colbourn2007handbook, editor={Charles J. Colbourn and Jeffrey H. Dinitz}, title={Handbook of Combinatorial Designs}, edition={2nd}, publisher={Chapman \& Hall/CRC}, year={2007}}

@inproceedings{junker2004quickxplain, author={Ulrich Junker}, title={{QUICKXPLAIN}: Preferred Explanations and Relaxations for Over-Constrained Problems}, booktitle={AAAI}, pages={167--172}, year={2004}}

@article{zeller2002simplifying, author={Andreas Zeller and Ralf Hildebrandt}, title={Simplifying and Isolating Failure-Inducing Input}, journal={IEEE Trans. Softw. Eng.}, volume={28}, number={2}, pages={183--200}, year={2002}}

@inproceedings{liffiton2013enumerating, author={Mark H. Liffiton and Ammar Malik}, title={Enumerating Infeasibility: Finding Multiple {MUSes} Quickly}, booktitle={CPAIOR}, series={LNCS}, volume={7874}, pages={160--175}, publisher={Springer}, year={2013}}

@inproceedings{marquessilva2013minimal, author={Joao Marques-Silva and Mikol{\'a}{\v{s}} Janota and Anton Belov}, title={Minimal Sets over Monotone Predicates in {B}oolean Formulae}, booktitle={CAV}, series={LNCS}, volume={8044}, pages={592--607}, publisher={Springer}, year={2013}}

@article{wald1945sequential, author={Abraham Wald}, title={Sequential Tests of Statistical Hypotheses}, journal={Ann. Math. Stat.}, volume={16}, number={2}, pages={117--186}, year={1945}}

@article{clopper1934use, author={C. J. Clopper and E. S. Pearson}, title={The Use of Confidence or Fiducial Limits Illustrated in the Case of the Binomial}, journal={Biometrika}, volume={26}, number={4}, pages={404--413}, year={1934}}

@misc{zimina2026comboscope, author={Anni Zimina and Orkhan Javadli and Javad Javadov}, title={{ComboScope}: Which Combinations of Input Conditions Break a Multimodal Decision Model}, year={2026}}

@article{hanley1983nothing, author={James A. Hanley and Abby Lippman-Hand}, title={If Nothing Goes Wrong, Is Everything All Right? {I}nterpreting Zero Numerators}, journal={JAMA}, volume={249}, number={13}, pages={1743--1745}, year={1983}}

@inproceedings{zimina2027context, author={Anni Zimina and Orkhan Javadli and Javad Javadov}, title={How Much Context Must a Safeguard Read? {C}ertifying Prefix and Full-Read Guards for {AI} Assistants and Agents}, booktitle={WSDM 2027 Workshop on Contextual Intelligence for {AI} Agents (Context4Agents)}, year={2027}}
\end{document}